\documentclass[10pt,a4paper]{article}
\usepackage[T1]{fontenc}
\usepackage[utf8]{inputenc}
\usepackage{lmodern}
\usepackage[margin=20mm]{geometry}
\usepackage{amsmath,amssymb,graphicx,booktabs,hyperref,microtype}
\usepackage{array,tabularx,enumitem,caption,subcaption,flafter}
\usepackage{needspace}
\usepackage[section]{placeins}
\usepackage[numbers,sort&compress]{natbib}
\usepackage{tikz}
\usetikzlibrary{arrows.meta,positioning}
\graphicspath{{figures/}}
\hypersetup{hidelinks,pdftitle={Swarlekha: Resource-Constrained Adaptation of Chatterbox for Nepali Text-to-Speech and Voice Cloning}}
\setlist[itemize]{leftmargin=1.4em,itemsep=2pt,topsep=4pt}
\setlist[enumerate]{leftmargin=1.5em,itemsep=2pt,topsep=4pt}
\newcolumntype{Y}{>{\raggedright\arraybackslash}X}
\newcommand{\secs}{\operatorname{SECS}}
\newcommand{\fzero}{{F_0}}
\title{\vspace{-1.3cm}\Large\bfseries
Swarlekha: Resource-Constrained Adaptation of Chatterbox for Nepali Text-to-Speech and Voice Cloning}

\author{
Indra Prasad Sapkota$^{1,*}$ \quad
Sneha Chhetri$^{1,*}$ \quad
Ashish Sigdel$^{1}$ \quad
Sijan Paudel$^{1}$ \quad
Nabin Lamichhane$^{1}$ \\[4pt]
\small $^{1}$ Department of Electronics and Computer Engineering,\\
\small Pashchimanchal Campus, Institute of Engineering, Tribhuvan University, Nepal\\[4pt]
\small $^{*}$ These authors contributed equally to this work.
}

\date{}

\begin{document}
\maketitle\vspace{-1.1em}
\begin{abstract}
Pretrained speech synthesis models offer a practical foundation for extending text-to-speech (TTS) to languages with limited paired speech and training resources. We present Swarlekha, a Nepali adaptation of Resemble AI's Chatterbox that combines a custom Devanagari byte-pair tokenizer with rank-8 low-rank adaptation of its T3 speech-token predictor. The speaker encoder, acoustic generator, and vocoder retain their pretrained weights. Corpus preparation uses publicly available Nepali audio and the accompanying transcriptions from OpenSLR, with audio standardization, voice activity detection, segmentation, and manifest construction. The training and validation splits contain 9,213 and 484 utterances, respectively, with mean durations of 3.52 and 3.55 seconds. Training uses FP16, a microbatch size of one, and 16-step gradient accumulation. The run exceeds 60 hours and ends at 35,900 of 50,000 planned steps, with the best validation loss of 2.1919 obtained at step 35,000. A listening evaluation with 30 usable responses yields a composite mean opinion score of 4.09/5 across naturalness, pronunciation, audio quality, and speaker similarity. Objective evaluation yields speaker embedding cosine similarity of 0.92, fundamental-frequency RMSE of 6.68 Hz, and pitch correlation of 0.93. A web application integrates Nepali and English synthesis pathways with reference-audio input, progress updates, playback, and download. The findings support the practical feasibility of adapting a pretrained speech-token pipeline for Nepali under constrained compute, while highlighting reference quality, pronunciation, and evaluation reproducibility as priorities for further work.

\end{abstract}

\section{Introduction and Motivation}
Reference-conditioned text-to-speech (TTS) aims to generate a requested utterance using vocal characteristics inferred from a short recording. This capability can support personalized screen readers, educational narration, audiobooks, and spoken interfaces without collecting a dedicated corpus for every target voice. For Nepali, however, limited curated speech and language-specific text processing make direct adoption of an English-oriented pretrained system difficult.

Nepali's Devanagari consonants, vowel signs, and conjuncts require suitable text units and paired speech supervision. Existing speech corpora provide paired recordings and transcriptions, but language adaptation still requires suitable audio preprocessing and consistent audio--text correspondence. Tokenizer construction, corpus preparation, model training, and evaluation must therefore be considered together.

Swarlekha builds on Resemble AI's Chatterbox~\cite{chatterbox}. We extend its text interface for Nepali and adapt the T3 speech-token model using LoRA~\cite{lora}, while retaining pretrained speaker and acoustic components. English and Nepali wrappers share a common generation interface. The study contributes an empirical account of Nepali corpus preparation, language adaptation, resource-constrained training, and system evaluation.

We use \emph{zero-shot} to denote reference-conditioned
synthesis for speakers excluded from Nepali adaptation
training, without speaker-specific parameter optimization
at inference. Language adaptation nevertheless requires
paired Nepali speech. The system supports English and
Nepali synthesis pathways, including Nepali-accented
English. Evaluation focuses on Nepali adaptation;
bilingual quality parity and evaluation-speaker overlap
with the original Chatterbox pretraining data were not
assessed.

Our contributions are:
\begin{itemize}
\item \textbf{Nepali adaptation:} Devanagari BPE vocabulary extension, resized text-side layers, and parameter-efficient T3 fine-tuning with pretrained speaker and acoustic components retained.
\item \textbf{Corpus preparation:} preprocessing of existing OpenSLR audio--text pairs through audio standardization, speech detection, segmentation, and manifest construction, together with sample and distribution diagnostics.
\item \textbf{Training and evaluation:} resource-constrained optimization, validation-based checkpoint selection, loss trajectories, listening-survey results, and objective speaker and pitch analysis.
\end{itemize}

\section{Related Work}
\paragraph{Reference-conditioned speech synthesis.}
Speaker encoding allows a reusable speaker representation to be inferred from a short recording rather than fitting a separate model to each voice~\cite{arik,ge2e}. VALL-E formulates TTS as language modeling over discrete neural-codec tokens~\cite{valle}. Chatterbox combines autoregressive speech-token prediction with separate acoustic and waveform generation~\cite{chatterbox}. Conditional flow matching provides a general framework for learning noise-to-data vector fields~\cite{flowmatching}, while HiFi-GAN established efficient adversarial waveform generation~\cite{hifigan}. Together, these methods provide the modeling foundation for reference-conditioned speech-token synthesis.

\paragraph{Nepali speech synthesis and adaptation.}
Bajracharya et al. describe Nepali Festival/unit-selection synthesis and the resource and linguistic work needed to build a natural-sounding voice~\cite{bajracharya}. Karki et al. explore transfer learning for Nepali voice cloning~\cite{karki}. These studies motivate language-specific text processing and transfer from pretrained speech models. Swarlekha investigates adaptation of the Chatterbox pipeline, with attention to tokenizer construction, corpus preparation, training diagnostics, and application integration.

\paragraph{Adaptation and speech resources.}
LoRA learns low-rank parameter updates while retaining a pretrained backbone~\cite{lora}. OpenSLR provides publicly available speech resources, including Nepali recordings and accompanying transcriptions~\cite{openslr_nepali}. Swarlekha uses existing OpenSLR audio--text pairs as the data source for T3 adaptation, with preprocessing and manifest construction described in Section~\ref{sec:dataset_preprocessing}.

\section{Methodology}
\subsection{Architecture and Reference Conditioning}
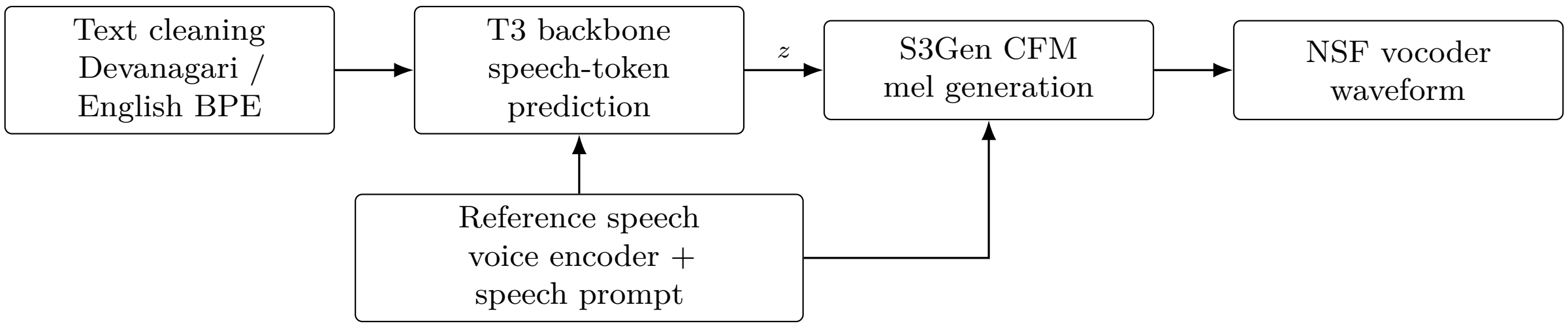
\begin{figure}[!htbp]
\centering
\begin{tikzpicture}[node distance=6mm and 8mm,>=Latex,
 box/.style={draw,rounded corners=2pt,align=center,font=\small,minimum height=10mm,text width=31mm},arr/.style={->,semithick}]
\node[box] (text) {Text cleaning\\Devanagari / English BPE};
\node[box,right=of text] (t3) {T3 backbone\\speech-token prediction};
\node[box,right=of t3] (flow) {S3Gen CFM\\mel generation};
\node[box,right=of flow] (voc) {NSF vocoder\\waveform};
\node[box,below=of t3,text width=43mm] (ref) {Reference speech\\voice encoder + speech prompt};
\draw[arr] (text)--(t3);\draw[arr] (t3)--node[above,font=\scriptsize]{$z$}(flow);\draw[arr] (flow)--(voc);
\draw[arr] (ref)--(t3);\draw[arr] (ref.east)-|(flow.south);
\end{tikzpicture}
\caption{Swarlekha synthesis workflow. Nepali adaptation changes BPE, the text embedding/head, and T3 adapters; reference encoding, acoustic decoding, and vocoding retain pretrained weights.}
\label{fig:architecture}
\end{figure}

Let $x$ be text and $a_{\mathrm{ref}}$ a reference waveform. The text tokenizer $\tau$, voice encoder $E$, and speech tokenizer $Q$ prepare text, identity, and acoustic-prompt information. T3 predicts speech tokens $z$, and S3Gen produces a mel representation $m$ followed by waveform $\hat a$:
\begin{align}
 s&=E(a_{\mathrm{ref}}),\qquad q=Q(a_{\mathrm{ref}}),\\
 z&\sim p_{\theta}(z\mid\tau(x),s,q),\\
 m&=G_{\phi}(z,c_{\mathrm{ref}}),\qquad \hat a=V_{\psi}(m).
\end{align}
Here $c_{\mathrm{ref}}$ comprises reference mel and x-vector conditioning. Speech tokens connect T3 to S3Gen, while the reference recording also conditions acoustic generation directly (Figure~\ref{fig:architecture}).

\paragraph{Pretrained speaker and acoustic modules.}
A three-layer LSTM speaker encoder maps 40-bin log-mel features to a normalized 256-dimensional speaker vector, using up to ten seconds of reference audio. Its pretrained speaker-verification role is distinct from the Nepali fine-tuning objective. The retained S3Gen stage uses conditional flow matching to obtain 80-bin acoustic features from predicted tokens and reference conditioning, followed by a neural source-filter vocoder in the HiFi-GAN family. The upstream implementation uses a \texttt{HiFTGenerator}~\cite{chatterbox}. These modules remain fixed during Nepali adaptation.

\begin{table}[!htbp]
\centering\small
\caption{Principal architecture specifications. Vocabulary entry counts and embedding dimensions describe distinct model properties.}
\label{tab:architecture}
\begin{tabularx}{\linewidth}{@{}lYl@{}}
\toprule Component & Specification & Value\\\midrule
Voice encoder & LSTM layers / hidden width & 3 / 256\\
 & Log-mel input / output d-vector & 40 / 256\\
 & Reference sampling rate / duration cap & 16 kHz / 10 s\\
 & Reference-duration range & 3--10 s\\
T3 & Backbone parameter count & 520 M\\
 & Transformer layers / hidden width & 30 / 1,024\\
 & Attention heads / head width & 16 / 64\\
 & Gated MLP intermediate width & 4,096\\
 & RMS normalization epsilon & $10^{-5}$\\
 & Speech-token vocabulary / embedding width & 8,194 / 1,024\\
Conditioning & Speaker projection / latent queries & 256 to 1,024 / 32\\
S3Gen & Mel output bins / working channel width & 80 / 256\\
\bottomrule
\end{tabularx}
\end{table}

\paragraph{T3 speech-token prediction.}
The pretrained Llama-based transformer combines text embeddings with speaker and speech-prompt conditioning. Its configuration is summarized in Table~\ref{tab:architecture}. For paired text $x$ and audio $a$, the speech-token prediction objective has the autoregressive form
\begin{equation}
\mathcal L_{\mathrm{AR}}=-\mathbb E_{(x,a)}\sum_{t=1}^{T_z}
\log p_{\theta}(z_t\mid z_{<t},\tau(x),s,q).
\label{eq:ar}
\end{equation}
Equation~\ref{eq:ar} expresses the speech-token prediction objective: each target token is predicted from the text, reference conditioning, and preceding speech tokens. Adaptation modifies the text interface and low-rank backbone parameters, while leaving the acoustic generation stages fixed.

\subsection{Nepali Tokenizer Construction and Adaptation}
Adaptation has two stages: construct a Nepali tokenizer, then adapt T3 using paired Nepali speech. We prepare a text corpus containing Devanagari characters and frequent words, extend the existing text interface using BPE pair merges, and save vocabulary and merge rules as \texttt{tokenizer.json}. Table~\ref{tab:tokenizer} records the available tokenizer settings.

\begin{table}[!htbp]
\centering\small
\caption{Text-interface adaptation and tokenizer training settings. Character coverage is a tokenizer configuration parameter.}
\label{tab:tokenizer}
\begin{tabularx}{\linewidth}{@{}lY@{}}
\toprule Setting & Value / adaptation\\\midrule
English / Nepali BPE vocabulary & 704 / 2,455 entries\\
Text embedding width & 1,024; unchanged\\
Approximate tokenizer training time & 1 hour\\
Start / stop token IDs & 255 / 0\\
Algorithm / separator & BPE / space\\
Tokenizer-level normalization & None\\
Character coverage & 1.0\\
Trainable adaptation components & T3 LoRA adapters; resized text embedding and text head\\
Retained pretrained components & Voice encoder; S3Gen flow decoder and vocoder\\
\bottomrule
\end{tabularx}
\end{table}

Increasing the vocabulary resizes the number of text embedding rows and text prediction outputs, rather than the transformer hidden width. For vocabulary $\mathcal V$ and width $d$, the matrices have shapes
\begin{equation}
E_{\mathrm{text}},W_{\mathrm{text}}\in\mathbb R^{|\mathcal V|\times d}.
\end{equation}
The text head is shown in linear-layer storage convention. The wrapper separately cleans input text and punctuation; this is distinct from tokenizer-level normalization. English tokenization remains available through the English pathway. Complex conjuncts and transliterated loanwords remain pronunciation challenges despite vocabulary coverage.

\subsection{Dataset Source and Preprocessing}
\label{sec:dataset_preprocessing}
The corpus is derived exclusively from publicly available Nepali audio recordings and their accompanying transcriptions distributed through OpenSLR~\cite{openslr_nepali}. We use the supplied transcriptions directly. Preprocessing standardizes recordings to 16 kHz mono and applies voice activity detection (VAD) and segmentation to prepare speech inputs for adaptation. JSON/CSV manifests associate each prepared audio sample with its corresponding transcript. Table~\ref{tab:pipeline} summarizes the workflow.

\begin{table}[!htbp]
\centering\small
\caption{OpenSLR corpus preparation and compilation pipeline.}
\label{tab:pipeline}
\begin{tabularx}{\linewidth}{@{}lYY@{}}
\toprule
Stage & Operations & Prepared output\\
\midrule
Data acquisition & Download Nepali audio and accompanying transcriptions from OpenSLR & Existing audio--text pairs\\
Standardization & Standardize audio to 16 kHz mono & Consistent audio format\\
Speech preparation & VAD and segmentation & Speech segments associated with supplied transcripts\\
Compilation & Construct JSON/CSV manifests & Organized audio--text records\\
Partitioning & Allocate records to training and validation subsets & Subsets for optimization and checkpoint selection\\
\bottomrule
\end{tabularx}
\end{table}

The prepared audio--text pairs were randomly divided
at the utterance level into training and validation
subsets containing 9,213 and 484 utterances, respectively.
This partitioning does not ensure speaker independence
between these two subsets. The validation subset was
used for checkpoint selection. Separately, voice-cloning
evaluation used speakers excluded from the Nepali
adaptation training set, as described in Section 5.1.
Duration and text-length statistics are summarized in
Table~\ref{tab:data}. The data loader batches corresponding
audio and transcripts, shuffles training examples, and
manages memory and worker loading for T3 adaptation.

\subsection{Corpus Examples and Distribution Analysis}
\begin{figure}[!htbp]
\centering
\begin{subfigure}{.49\linewidth}\includegraphics[width=\linewidth]{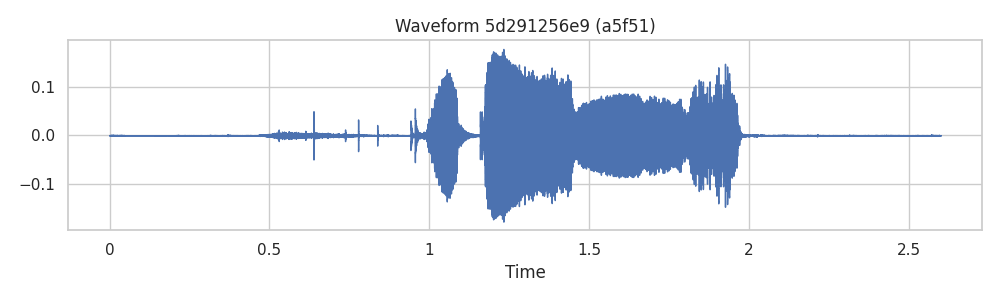}\caption{Training waveform}\end{subfigure}\hfill
\begin{subfigure}{.49\linewidth}\includegraphics[width=\linewidth]{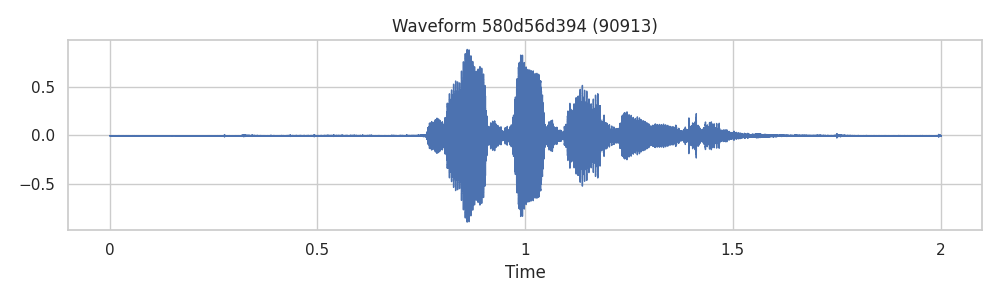}\caption{Validation waveform}\end{subfigure}
\par\smallskip
\begin{subfigure}{.49\linewidth}\includegraphics[width=\linewidth]{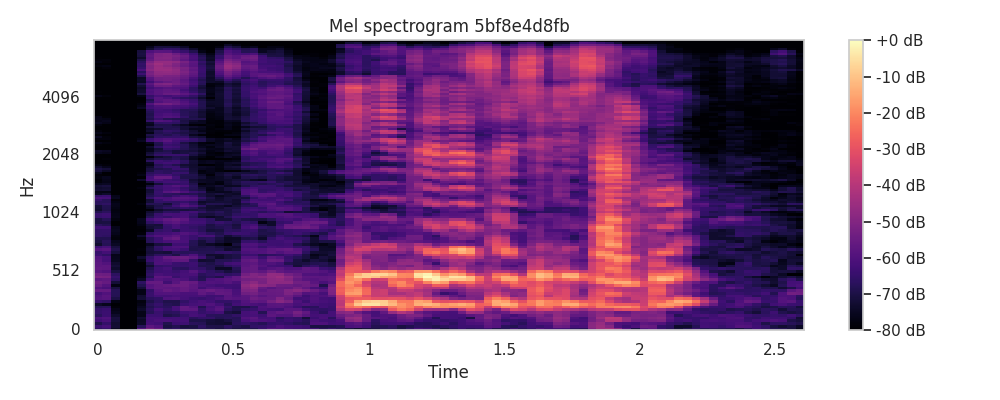}\caption{Training mel example}\end{subfigure}\hfill
\begin{subfigure}{.49\linewidth}\includegraphics[width=\linewidth]{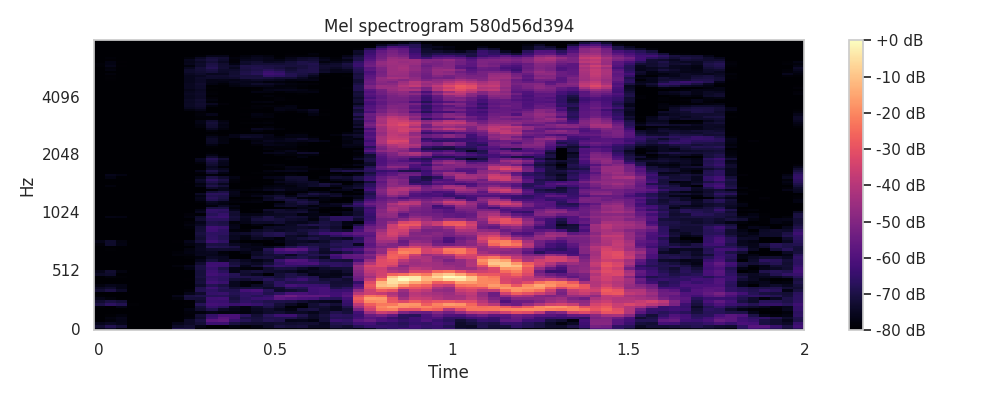}\caption{Validation mel example}\end{subfigure}
\caption{Corpus waveform and mel-spectrogram examples. The training panels show distinct records; the validation panels correspond to the same displayed identifier.}
\label{fig:samples}
\end{figure}

Figure~\ref{fig:samples} presents training and validation waveform and mel-spectrogram examples. Waveforms reveal active speech, pauses, and relative amplitude, while mel views show time-varying harmonic and spectral structure. The training panels illustrate distinct records, and the validation panels show a shared record. These diagnostics characterize corpus acoustics before model evaluation.

\begin{table}[!htbp]
\centering\small
\caption{Training and validation corpus statistics. Speaker counts refer to individual subsets and do not imply disjoint speaker identities; the tokenizer for the token-length statistic is unspecified.}
\label{tab:data}
\begin{tabular}{@{}lrr@{}}
\toprule Statistic & Training & Validation\\\midrule
Utterances & 9,213 & 484\\
Speakers & 526 & 307\\
Mean duration (s) & 3.52 & 3.55\\
Median duration (s) & 3.30 & 3.30\\
Mean text length (characters) & 19.21 & 19.09\\
Mean text length (tokens) & 2.96 & 2.98\\
\bottomrule
\end{tabular}
\end{table}

\begin{figure}[!htbp]
\centering
\begin{subfigure}{.49\linewidth}\includegraphics[width=\linewidth]{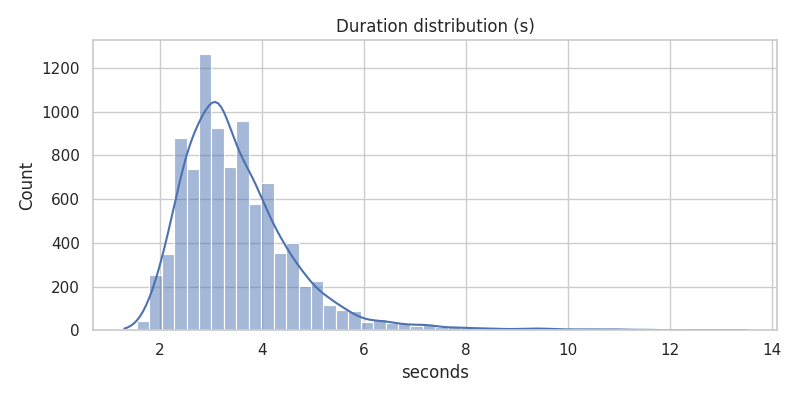}\caption{Audio duration}\end{subfigure}\hfill
\begin{subfigure}{.49\linewidth}\includegraphics[width=\linewidth]{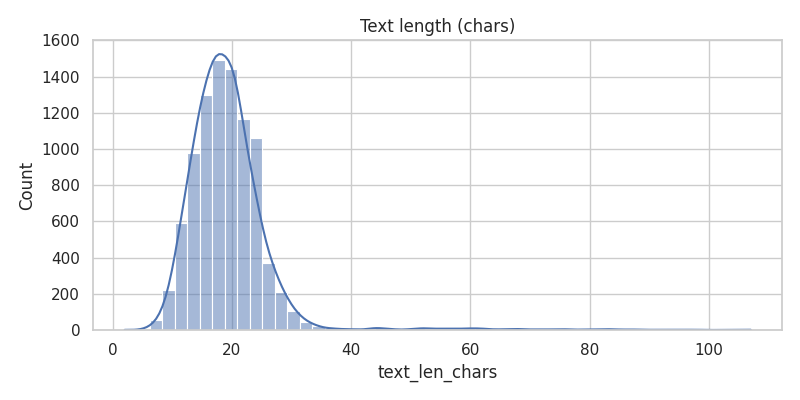}\caption{Text character count}\end{subfigure}
\caption{Distributions of utterance duration and transcript character count. Subset summary statistics are given in Table~\ref{tab:data}.}
\label{fig:distributions}
\end{figure}

Figure~\ref{fig:distributions} shows the duration and text-length distributions. Both contain a concentration of short utterances and a right tail. The training and validation subsets have similar mean durations and transcript lengths. Based on the utterance counts and rounded mean durations, the subsets contain approximately 9.01 and 0.48 hours of audio, respectively. Speaker counts are calculated within each subset; they do not establish a disjoint partition or a combined unique-speaker total.

\section{Experimental Setup and Training}
\subsection{Adaptation Procedure and Compute}
After corpus preparation and tokenizer construction, the T3 text embedding and prediction head are resized to the Nepali vocabulary. Pretrained T3 weights provide the initialization, while LoRA supplies a low-rank update to adapted backbone matrices~\cite{lora}:
\begin{equation}
W=W_0+\frac{\alpha}{r}BA,\quad
B\in\mathbb R^{d_{\mathrm{out}}\times r},\quad
A\in\mathbb R^{r\times d_{\mathrm{in}}}.
\end{equation}
We train the low-rank backbone updates and resized text-side layers jointly using the configuration in Table~\ref{tab:training}. Speaker and S3Gen modules remain fixed. Audio--text batches provide target speech sequences and linguistic conditioning for token prediction, and training and validation log-losses monitor optimization and generalization.

\begin{table}[!htbp]
\centering\small
\caption{Training configuration and checkpointing procedure. Average learning rate and memory are logged summaries, not initial learning rate or peak VRAM requirements.}
\label{tab:training}
\begin{tabularx}{\linewidth}{@{}lY@{}}
\toprule Setting & Value\\\midrule
Device / precision & CUDA / FP16 mixed precision\\
LoRA rank & 8\\
Microbatch / gradient accumulation & 1 / 16\\
Effective batch size & 16\\
Mean learning rate  & $1.35\times10^{-5}$ \\
Training time & More than 60 hours\\
Steps per epoch / target epochs & 575 / 87\\
Maximum planned / last logged steps & 50,000 / 35,900\\
Regular checkpoint interval & Every 1,000 global steps\\
Best / regular checkpoint counts & 56 / 35 \\
Validation evaluations / run status & 71 / interrupted\\
Selection rule / saved weights & Lowest validation loss / \texttt{.pt} checkpoint\\
\bottomrule
\end{tabularx}
\end{table}

Gradient accumulation collects gradients over successive microbatches before an optimizer update, providing the effective batch size shown in the table under limited activation memory. We monitor training and validation losses throughout the run, save regular checkpoints, and update the best checkpoint when validation improves. At inference, adapted T3 and text-side parameters are loaded alongside the fixed pretrained components.

\subsection{Training Diagnostics and Selected Checkpoint}
\begin{figure}[!htbp]
\centering
\begin{subfigure}{.55\linewidth}\includegraphics[width=\linewidth]{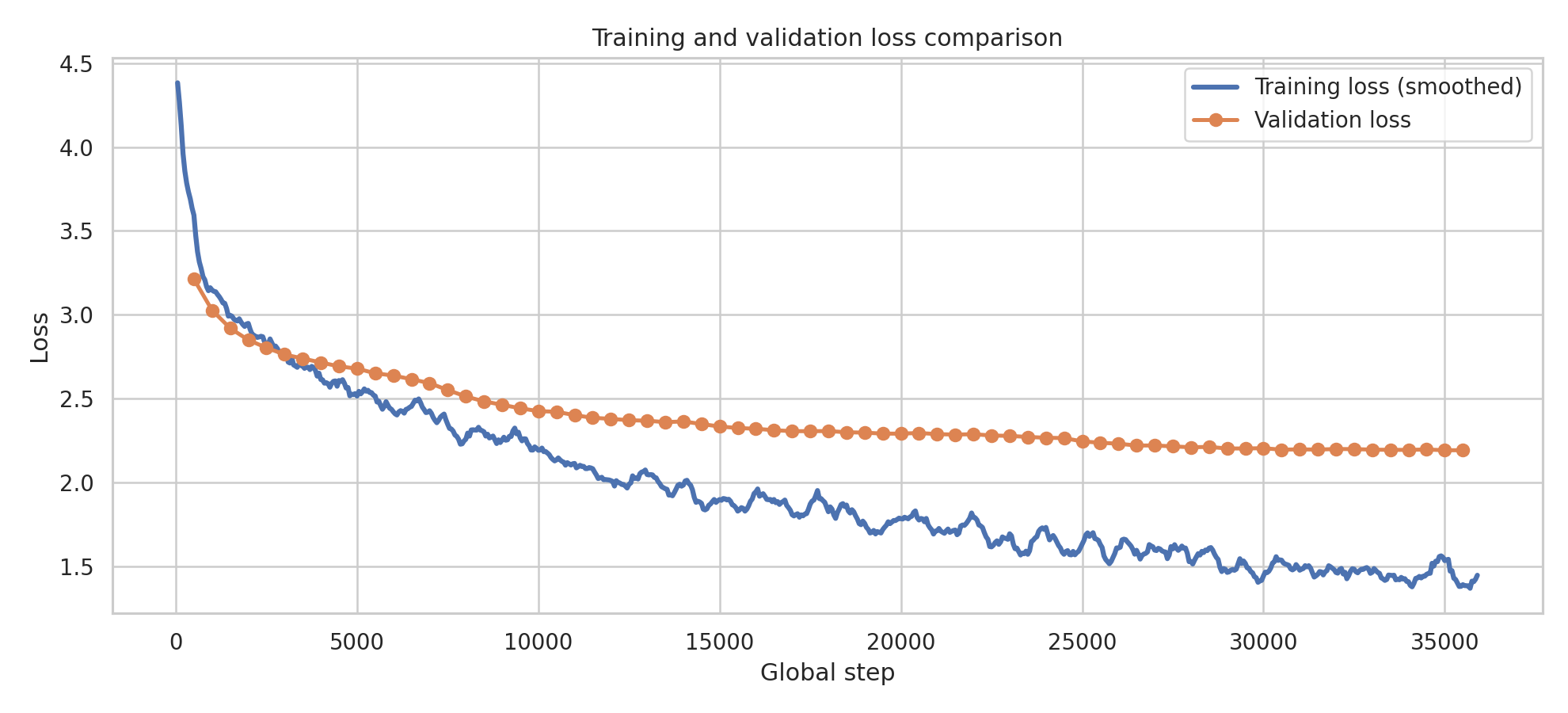}\caption{Training and validation losses}\end{subfigure}\hfill
\begin{subfigure}{.43\linewidth}\includegraphics[width=\linewidth]{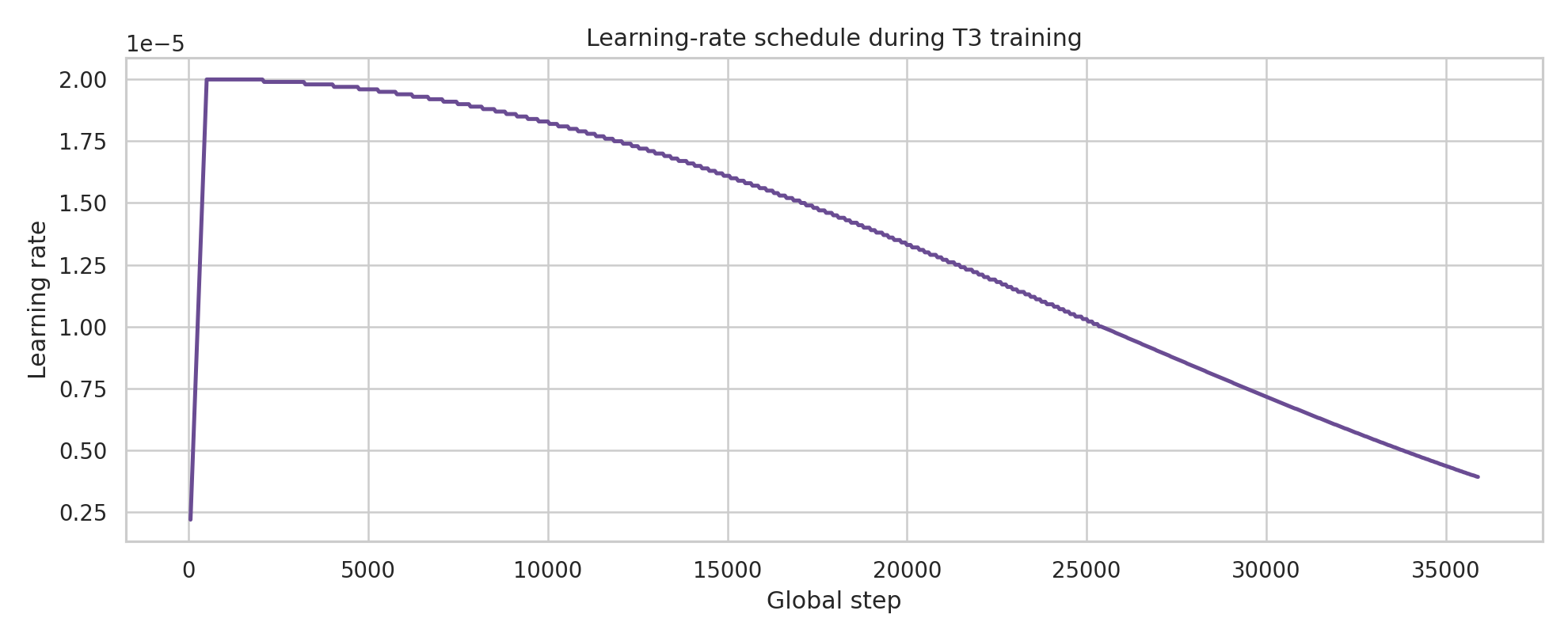}\caption{Learning-rate schedule}\end{subfigure}
\caption{T3 training diagnostics: smoothed training loss, validation loss, and the learning-rate schedule. Checkpoint-level values are summarized in Table~\ref{tab:loss}.}
\label{fig:training}
\end{figure}

Figure~\ref{fig:training} presents the training and validation trajectories together with the learning-rate schedule. Training loss drops rapidly at the beginning and continues declining, while validation improvement becomes progressively smaller. The learning rate rises initially and subsequently decays. The smoothed training trajectory emphasizes the overall optimization trend; exact checkpoint losses are summarized in Table~\ref{tab:loss}.

\begin{table}[!htbp]
\centering\small
\caption{Training-loss summary and validation-based checkpoint selection.}
\label{tab:loss}
\begin{tabular}{@{}lrl@{}}
\toprule Diagnostic & Value & Location\\\midrule
Initial logged training loss & 4.3833 & Step 50\\
Last logged training loss & 1.6503 & Step 35,900\\
Minimum logged training loss & 1.1929 & Step 33,650; epoch 59\\
Mean / median training loss & 1.9529 / 1.8201 & Logged run\\
Absolute training-loss reduction & 2.7330 & Initial to last\\
Relative training-loss reduction & 62.35\% & Initial to last\\
Best validation loss & 2.1919 & Step 35,000; epoch 61\\
Last validation loss & 2.1922 & Epoch 62\\
Validation-loss reduction & 31.76\% & Logged run\\
Approximate plateau onset & 25,000 & Global steps\\
\bottomrule
\end{tabular}
\end{table}

We select the checkpoint with the lowest validation loss. Validation improvement becomes marginal from approximately the plateau onset in Table~\ref{tab:loss}, while training loss continues to decrease. The compute-limited run ends after the last logged update without completing the planned budget. The selected checkpoint precedes the final update. The widening train--validation gap suggests diminishing generalization benefit, although the experiment does not isolate the contributions of corpus noise, optimization, or model capacity.

\section{Evaluation Methodology}
\subsection{Subjective Listening Survey}
We evaluated perceptual quality using a listening survey
with 30 usable responses. All speakers used for
voice-cloning evaluation were excluded from the Nepali
adaptation training set. Synthesis used reference recordings
from these speakers without speaker-specific parameter
updates at inference. Listeners compared original and
synthesized audio for five reference samples, labeled
S1--S5, and rated naturalness, pronunciation/clarity,
audio quality, and perceived speaker similarity.
The reference samples varied in gender, microphone and
recording setup, and speaking style, including paused
speech, casual conversation, public-address recordings,
and proverbs. These factors varied jointly across samples
rather than forming a controlled factorial design.

\begin{table}[!htbp]
\centering\small
\caption{Listening evaluation design and rating anchors.}
\label{tab:survey}
\begin{tabularx}{\linewidth}{@{}lY@{}}
\toprule Element & Design\\\midrule
Comparison & Original audio versus synthesized/cloned voice\\
Evaluation responses & 30 usable responses\\
Samples & Five reference samples, S1--S5\\
Dimensions & Naturalness; pronunciation/clarity; audio quality; speaker similarity\\
Rating scale & 1: Bad; 2: Poor; 3: Fair; 4: Good; 5: Excellent\\
Separate overall-model item & Mean rating 3.80/5\\
\bottomrule
\end{tabularx}
\end{table}

For a set of $N_r$ ratings $r_i$, the mean opinion score (MOS) is
\begin{equation}
\operatorname{MOS}=\frac{1}{N_r}\sum_{i=1}^{N_r}r_i.
\end{equation}
We summarize the results by sample and perceptual dimension. The composite MOS averages across the four dimensions and is distinct from naturalness-only MOS. A separate overall-model question captures a broader impression of the system and is summarized independently. Results are descriptive means; rating-level dispersion and confidence intervals are not available.

\subsection{Objective Speaker Similarity and Pitch Evaluation}
Speaker embedding cosine similarity compares synthesized and original/reference embeddings:
\begin{equation}
\secs=\frac{e_{\mathrm{syn}}^{\mathsf T}e_{\mathrm{ref}}}{\|e_{\mathrm{syn}}\|_2\|e_{\mathrm{ref}}\|_2}.
\end{equation}
Higher similarity indicates closer speaker representations under the embedding model; the mathematical range is $[-1,1]$. SECS summarizes identity-related embedding agreement and complements perceptual similarity ratings.

Pitch evaluation uses fundamental-frequency RMSE and Pearson correlation. For corresponding valid frames $\mathcal I$, let $f_i^s,f_i^r$ denote synthesized and reference pitch:
\begin{align}
\fzero_{\mathrm{RMSE}}&=\sqrt{\frac{1}{|\mathcal I|}\sum_{i\in\mathcal I}(f_i^s-f_i^r)^2},\\
\fzero_{\mathrm{corr}}&=\frac{\sum_{i\in\mathcal I}(f_i^s-\bar f^s)(f_i^r-\bar f^r)}{\sqrt{\sum_{i\in\mathcal I}(f_i^s-\bar f^s)^2}\sqrt{\sum_{i\in\mathcal I}(f_i^r-\bar f^r)^2}}.
\end{align}
RMSE measures absolute pitch deviation, whereas correlation measures agreement in contour variation. These comparisons require meaningful temporal correspondence and valid voiced-frame estimates; correlation also requires non-degenerate contours. The evaluation is exploratory because the embedding checkpoint, pitch extractor, alignment procedure, voiced-frame policy, and objective sample count are not fully specified. Pitch agreement is therefore interpreted as agreement within the evaluated comparisons rather than demonstrated prosody transfer to arbitrary text.

\section{Results and Discussion}
\subsection{Per-Speaker Subjective Results}
Table~\ref{tab:mos} presents the per-speaker perceptual results. The composite score indicates favorable listener perceptions for the evaluated samples, with clear variation across voices/conditions. S5 receives the highest overall rating and S1 the lowest. Naturalness is S1's weakest dimension, whereas pronunciation receives relatively favorable ratings across the sample set.

\begin{table}[!htbp]
\centering\small
\caption{Per-speaker perceptual results. All dimensions use the rating scale in Table~\ref{tab:survey}.}
\label{tab:mos}
\begin{tabular}{@{}lrrrrr@{}}
\toprule Sample & Naturalness & Pronunciation & Quality & Similarity & Composite MOS\\\midrule
S1 & 3.40 & 4.10 & 3.80 & 3.70 & 3.75\\
S2 & 3.70 & 4.00 & 4.10 & 3.70 & 3.88\\
S3 & 3.90 & 4.30 & 4.20 & 3.80 & 4.05\\
S4 & 4.10 & 4.40 & 4.30 & 4.00 & 4.20\\
S5 & 4.50 & 4.60 & 4.50 & 4.60 & 4.55\\\midrule
\multicolumn{5}{@{}l}{\textbf{Overall composite MOS}} & \textbf{4.09}\\
\bottomrule
\end{tabular}
\end{table}

The unweighted mean of the five displayed naturalness values is 3.92/5; the corresponding pronunciation, quality, and similarity means are 4.28, 4.18, and 3.96. These calculations use rounded sample means rather than pooled listener-level ratings. Averaging the four dimension means gives 4.085, consistent with the composite MOS of 4.09 after rounding. Ordinary conversational speech receives the most favorable ratings, suggesting that clean, continuous reference speech is easier to reproduce than irregularly paused or noisy material. S5 is also the most frequently preferred voice. However, speaker identity, linguistic content, and recording conditions vary together, so the differences are descriptive rather than a controlled estimate of any single condition's effect. The separate overall-model rating in Table~\ref{tab:survey} is preserved as a distinct survey quantity and is not substituted for the headline MOS.

\subsection{Objective Evaluation Results}
Table~\ref{tab:results} summarizes the perceptual and objective evaluation. The composite MOS is 4.09/5, SECS is 0.92, pitch RMSE is 6.68 Hz, and pitch correlation is 0.93. These values characterize the evaluated system and recording comparisons. They are not estimates of improvement over an unadapted or competing model.

\begin{table}[!htbp]
\centering\small
\caption{Perceptual and objective evaluation outcomes. Objective results are exploratory; protocol limitations are discussed in Section~\ref{sec:limitations}.}
\label{tab:results}
\begin{tabularx}{\linewidth}{@{}lrY@{}}
\toprule Metric & Value & Interpretation\\\midrule
Composite MOS & \textbf{4.09}/5 & Aggregate perceptual quality across four dimensions\\
SECS & \textbf{0.92} & Speaker embedding agreement\\
$\fzero_{\mathrm{RMSE}}$ & \textbf{6.68} Hz & Pitch deviation within the evaluated comparisons\\
$\fzero_{\mathrm{corr}}$ & \textbf{0.93} & Agreement in pitch-contour variation\\
\bottomrule
\end{tabularx}
\end{table}

The SECS value indicates close embedding agreement
between synthesized and reference voices, while the pitch
metrics indicate close numerical agreement between the
compared contours. These measures complement the listening
survey by characterizing speaker representation, absolute
pitch, and pitch-contour variation. The listening evaluation
provides preliminary evidence of reference-conditioned
voice cloning for speakers unseen during Nepali adaptation
training. Interpretation of the objective scores remains
limited by the incompletely specified measurement protocol.
The evaluation does not establish superiority over
alternative systems or performance across a broader
population of unseen speakers.

\subsection{Preliminary MCD, PESQ, and STOI Evaluation}
We also explored mel-cepstral distortion (MCD), perceptual evaluation of speech quality (PESQ), and short-time objective intelligibility (STOI). Preliminary outputs were unstable and inconsistent with perceptual observations, so these measures were excluded from the quantitative summary. Temporal misalignment and differences in pause duration are plausible explanations because valid synthesized utterances can differ from reference timing.

This instability is specific to the current evaluation and does not establish a general limitation of these metrics for neural synthesis. Reliable use requires appropriate comparison pairs, compatible preprocessing, and validated alignment. Pitch-based evaluation is subject to the same correspondence requirements. The observations support preliminary feasibility; matched baselines and ablations are needed to quantify the contribution of individual adaptation choices.

\section{Inference and Practical System Integration}
At inference, the wrapper cleans text and punctuation, selects the language tokenizer, adds boundary tokens, and prepares reference speaker and prompt conditioning. T3 then generates speech tokens autoregressively, after which S3Gen decodes mels and the vocoder synthesizes the waveform. Representative inputs include ``Hello, how are you?'' in English and a Nepali sentence meaning ``Welcome to Nepal'' (romanized here as ``Nepalma swagat chha''). Both pathways use the same reference-conditioned synthesis interface.

The model package exposes \texttt{generate(text, audio\_prompt\_path)} through English and Nepali wrappers. A FastAPI backend manages on-demand model loading and cached weights, validates text/audio requests, and serves generated audio to a React/TypeScript client. One language model is active at a time to reduce memory pressure. The client supports reference upload or recording, text entry, progress display, playback, and download. Server-Sent Events carry generation progress; cancellation terminates processing and triggers temporary-file cleanup. Progress streaming is distinct from streaming audio synthesis. The output path applies Resemble AI's Perth watermark. Detection performance and watermark robustness are outside the scope of this evaluation.

\section{Limitations and Future Work}
\label{sec:limitations}
\paragraph{Data and text quality.}
Some generated voices contain static or buzzing. The contribution of source-recording quality to these artifacts has not been isolated. Poor reference microphones and reverberation can also propagate unwanted acoustics. Devanagari conjuncts (\emph{juktakshara}) and English loanwords written in Nepali script sometimes produce unfavorable token splits, mispronunciations, or omitted letter components. Cleaner recordings and targeted pronunciation tests are needed.

\paragraph{Compute and latency.}
Limited, low-cost GPU access and notebook interruptions constrained training and hyperparameter exploration. Consumer hardware incurs delays of several seconds for short outputs, and no standardized latency distribution or real-time factor is provided. Quantization, distillation, and streaming acoustic/token generation are therefore future deployment directions rather than demonstrated results.

\paragraph{Evaluation and reproducibility.}
The listening evaluation is based on five samples and
30 usable survey responses. Although evaluation speakers
were excluded from Nepali adaptation training, the limited
stimulus set, jointly varying recording conditions, and
absence of rating-level dispersion restrict generalization
and uncertainty analysis. The random utterance-level
training--validation split does not ensure speaker
independence between those subsets. Overlap between
evaluation speakers and the original Chatterbox pretraining
data was not assessed. The experiment also lacks matched
baseline comparisons, tokenizer or adapter ablations,
and a separate bilingual quality analysis. Incomplete
specification of objective sample counts, embedding
extraction, pitch estimation, alignment, and voiced-frame
handling limits reproducibility of SECS and pitch scores.
Reproducible replication further requires versioned
training and evaluation code, software dependencies,
optimization settings, seeds, adapter configuration,
and checkpoint identities. These limitations motivate
a larger, independently specified benchmark.

\paragraph{Extensions.}
Priorities include a curated studio-quality corpus, reference enhancement validated for speaker-cue preservation, reproducible speaker-disjoint evaluation, mobile/edge deployment, and controls for pitch, speed, and emotion. Extensions to Maithili, Bhojpuri, Newar, and Tharu require language-specific resources and evaluation. Authorized reference recordings, documented source permissions, and clear synthetic-audio labeling should accompany broader use.

\Needspace{8\baselineskip}
\section{Conclusion}
Swarlekha demonstrates a practical approach to Nepali TTS and reference-conditioned voice cloning through corpus preparation, Devanagari tokenizer construction, and LoRA adaptation of Chatterbox's T3 speech-token model. The pretrained speaker and acoustic modules remain fixed. FP16 training with gradient accumulation supports adaptation under constrained compute, and validation-based checkpoint selection yields a best loss of 2.1919. A 30-response listening evaluation produces a composite MOS of 4.09/5, accompanied by exploratory SECS of 0.92, pitch RMSE of 6.68 Hz, and pitch correlation of 0.93. The web application makes the adapted pipeline accessible through a common Nepali and English interface. Future work should prioritize cleaner speech resources, pronunciation coverage, controlled baselines, speaker-disjoint evaluation, and efficient inference.

\section*{Data and Software Availability}
The manuscript source and figures accompany this preprint. The source speech recordings and transcriptions are available through OpenSLR~\cite{openslr_nepali} and remain subject to the original dataset license and access conditions. Training recordings, raw listener responses, and model checkpoints are not redistributed with this manuscript. Code for training and inference is available at \url{https://github.com/bishal2059/swarlekha}.

\section*{Responsible Use}
Voice cloning should use authorized reference recordings, clearly identify synthetic speech, and protect uploaded audio. The application incorporates watermarking, but this study does not evaluate safeguards against impersonation or other misuse.

\Needspace{8\baselineskip}
\section*{Acknowledgments}
We thank Asst. Prof. Nabin Lamichhane for supervision and guidance, and acknowledge Resemble AI and the developers of the pretrained components, speech resources, and preparation tools used in this study.

\section*{Use of Generative AI}
OpenAI's GPT-6.1 Sol was used to assist with drafting and restructuring the manuscript, revising language for clarity, preparing LaTeX content, and identifying inconsistencies in the supplied project materials. The experimental measurements reported in this manuscript originate from the underlying study and were not generated by the AI tool. The authors retain full responsibility for the manuscript's accuracy, interpretation of results, references, and final content.

\end{document}